\documentclass[aps,prl,reprint,superscriptaddress]{revtex4-2}

\usepackage{amsmath,amssymb}
\usepackage{xcolor}
\usepackage{graphicx,tikz}
\usetikzlibrary{arrows.meta}
\usepackage[colorlinks=true,citecolor=blue,linkcolor=blue,urlcolor=blue]{hyperref}

\usepackage{bm}
\usepackage{braket}
\usepackage{extarrows}

\newcommand{\sectionheading}[1]{{\noindent\itshape\textbf{#1.} --- }}

\begin{document}

\title{Opening the Black Box of Feynman Integral Reduction}

\author{Ziwen Wang}
\affiliation{Zhejiang Institute of Modern Physics, School of Physics,
Zhejiang University, Hangzhou 310027, China}
\author{Li Lin Yang}
\affiliation{Zhejiang Institute of Modern Physics, School of Physics,
Zhejiang University, Hangzhou 310027, China}

\begin{abstract}
We uncover a new mathematical structure for Feynman integral reduction
based on the critical-point quotient ring. It provides a constructive
route to ``good bases'' in which the reduction coefficients take a
simpler form. It also organizes these coefficients recursively, making
their extensive shared structure explicit. We demonstrate substantial
gains in computational efficiency on state-of-the-art multiloop
reduction problems. We believe this approach will enable new results in
collider phenomenology and deepen our understanding of scattering amplitudes.
\end{abstract}

\maketitle

\sectionheading{Introduction}
Feynman integral is an essential tool for perturbative calculations in quantum field theories, with applications ranging from collider physics to gravitation and cosmology. 
In cutting-edge problems, one often encounters a huge number of Feynman integrals. The standard strategy is to reduce them into linear combinations of a finite set of master integrals (MIs):
\begin{equation}
    I_i(\vec{s},d) = \sum_j c_{ij}(\vec{s},d) M_j(\vec{s},d) \,,
\end{equation}
where $I_i$ denote (combinations of) scalar integrals to be computed (which will be called ``targets'' henceforth), $M_j$ are MIs or the ``basis'', and $c_{ij}$ are reduction coefficients as rational functions of the kinematic parameters $\vec{s}$ and the spacetime dimension $d$.
The number of MIs is usually much smaller than the number of targets, which significantly simplifies the calculation.
Furthermore, the \textit{de facto} standard for evaluating MIs, the method of differential equations~\cite{Kotikov:1990kg, Kotikov:1991pm, Remiddi:1997ny, Gehrmann:1999as, Henn:2013pwa}, also relies on the reduction process, which are used to express the derivatives of the MIs in terms of themselves.

In multi-loop calculations, the standard approach to obtain the reduction coefficients utilizes the integration-by-parts (IBP) identities~\cite{Tkachov:1981wb,Chetyrkin:1981qh}, which are linear relations among Feynman integrals that can be generated and solved using the Laporta algorithm~\cite{Laporta:2000dsw}. In complicated problems, the size of the linear systems can be extremely large, and it is almost impossible to solve them analytically. Therefore, modern IBP reduction programs \cite{Guan:2024byi, Wu:2025aeg, Lange:2025fba, Smirnov:2025prc} usually employ finite-field methods to reconstruct the rational functions $c_{ij}(\vec{s},d)$ from numerical probes. The computational cost for the reconstruction increases dramatically with the complexity of the coefficients. In cutting-edge calculations, the numerator and denominator of the rational coefficients can be polynomials of $\mathcal{O}(10)$ parameters with degrees of $\mathcal{O}(100)$, which makes the reconstruction extremely expensive. Moreover, the resulting expressions are often prohibitively large for further manipulations and numerical evaluations. In many phenomenologically relevant problems, integral reduction has become the bottleneck of the whole calculation.

Given the above situation, it is highly desirable to have a deeper understanding of the structure of the reduction coefficients, which could lead to more efficient methods to obtain them and more economical ways to express them. However, the finite-field-based IBP reduction is essentially a black box: it only delivers the final output, while the underlying structure of the reduction process is obscured. As a result, one can only analyze the large expressions to search for hidden structures. For example, it is empirically observed that when a suitable basis is chosen, the denominators of the reduction coefficients can be factorized into $d$-dependent factors and kinematics-dependent factors~\cite{Smirnov:2020quc, Usovitsch:2020jrk, Boehm:2020ijp}. However, the origin of this structure is not clear from the reduction process, and such good bases are usually found by trial-and-error.

With such good bases, the kinematics-dependent factors in the denominators can be constructed from the differential equations \cite{Li:2026vyh}, part of which are related to the Landau singularities of Feynman integrals and are relatively well-understood~\cite{Landau:1959fi, Fevola:2023kaw, Jiang:2024eaj, Coro:2025kha}. However, the origin of the $d$-dependent factors is still mysterious. Furthermore, the structure of the numerators is much less understood, which is usually non-factorizable and involves large polynomials in both $d$ and the kinematic parameters. If the reduction coefficients have been reconstructed, one may apply the multivariate partial-fraction decomposition to simplify them for smaller size and faster evaluation~\cite{Boehm:2020ijp, Heller:2021qkz, Bendle:2021ueg}, but it remains unclear how to obtain such simplified expressions directly out of the reduction process.

Last but not least, it is reasonable to expect that the reduction coefficients of different targets onto the same MI should share some common information. In the storage and numerical evaluation of large expressions, it is important to know as much common information as possible to reduce the cost of space and time. However, in the IBP reduction process, each coefficient is reconstructed independently, and the potentially shared information is lost. Hence, without guidance, one can only resort to algorithms of common sub-expression elimination, which is very expensive.

In this Letter, we attempt to open the black box of integral reduction and reveal a beautiful structure behind it. Our main findings can be summarized as follows:
\begin{itemize}
    \item There is a deep connection between IBP reduction (as a noncommutative algebraic problem) and the commutative quotient-ring reduction governed by the Symanzik polynomials, which was never revealed in the literature.
    \item The reduction process can be organized in a recursive structure starting from the top sector and descending into each sub-sectors, which allows us to design a highly-efficient reduction algorithm and to obtain new reduction results for highly nontrivial integral families.
    \item Accordingly, the reduction coefficients can be organized into a network structure, where each node corresponds to a sector and contains rational building blocks that are used to assemble the final coefficients. The nodes are shared among different targets, which allows us to store and evaluate the coefficients much more efficiently.
    \item The $d$-dependent factors in the denominators of the reduction coefficients can be understood from the Newton polytope of the Symanzik polynomials, which provides a geometric interpretation of the good bases, and allows us to determine them before performing the reduction.
\end{itemize}
In the following Sections, we will explain the above points in more detail, and present examples to demonstrate the efficiency of our method. Detailed derivations and additional examples are provided in the Appendix.

\sectionheading{Relating IBP and quotient-ring reductions}
We consider IBP relations in an $L$-loop integral family with $N$ propagators in the Lee--Pomeransky (LP) representation~\cite{Lee:2013hzt}. We deal with integrals with numerators (ranks) using the standard trick by converting them into higher powers of propagators (dots) at the price of introducing dimension-shifted integrals (see, e.g.,~\cite{Tarasov:1996br, Smirnov:2012gma, Chen:2019mqc, Lu:2024dsb, Wang:2024hsm}).

Let $\bm{x} = (x_1,\cdots,x_N)$ denote Feynman parameters, $\lambda \equiv -d/2$, and $G(\bm{x})$ be the LP polynomial. To account for dimension shifts, we introduce an additional variable $x_0$ and denote $\hat{\bm{x}} = (x_0, \bm{x})$. We then define the integrals
\begin{equation}
    J[P_{\bm{\sigma}}(\hat{\bm{x}})] = \int_{\mathbb{R}_+^{N+1}} \prod_{i=0}^{N}\frac{\mathrm{d}x_i\,x_i^{\sigma_i - 1 + \lambda\rho_i}}{\Gamma(\sigma_i+\lambda\rho_i)} P_{\bm{\sigma}}(\hat{\bm{x}}) \, e^{\lambda x_0 G(\bm{x})} ,
    \label{eq:J-integral}
\end{equation}
where $\bm{\sigma}=(\sigma_1,\cdots,\sigma_N)$ is a sector-label: $\sigma_i = 1$ if $x_i$ corresponds to a propagator, while $\sigma_i = 0$ if $x_i$ corresponds to an irreducible scalar product (ISP), in which case $x_i$ is absent in the polynomial $P_{\bm{\sigma}}(\hat{\bm{x}})$; $\rho_1,\cdots,\rho_N$ are analytic regulators and are set to zero at the end of the calculation. In that limit, if $\sigma_i = 0$, we have
\begin{equation}
\frac{x_i^{-1+\lambda\rho_i}}{\Gamma(\lambda\rho_i)}
\xrightarrow{\rho_i\to0}\delta(x_i) \,,
\label{eq:boundary-delta}
\end{equation}
in the distributional sense, and the integral lives in a sub-sector. We fix $\sigma_0 = 0$ and $\rho_0 = -1$.
For our purpose, we consider two possible forms of the polynomial $P_{\bm{\sigma}}(\hat{\bm{x}})$: it is either a monomial, or consists of derivatives of $G(\bm{x})$ multiplied by a suitable power of $x_0$. The latter form originates from converting numerators to dots.

A $J$-integral is related to a Feynman integral by a normalization factor, which can be seen by integrating over $x_0$ in Eq.~\eqref{eq:J-integral} and comparing it to the LP representation. At this point, it is enough to note that this factor is a function of $\lambda$, and is independent of kinematic parameters. The IBP relations among the $J$-integrals can be expressed as equivalence relations among the integrands:
\begin{align}
    0 &\xlongequal{\text{IBP}} \left( \frac{\partial_i}{\lambda}
    + \frac{1}{\lambda} \lambda t_i + f_i \right) P_{\bm{\sigma}}(\hat{\bm{x}}) \,, \quad \forall\sigma_i = 1 \,, \nonumber
    \\
    0 &\xlongequal{\text{IBP}} \left( \frac{x_0\partial_0}{\lambda}
    + f_0 \right) P_{\bm{\sigma}}(\hat{\bm{x}}) \,,
    \label{eq:regulated-ibp}
\end{align}
where $\partial_i \equiv \partial/\partial x_i$, $f_0 \equiv x_0G-1$, and for $i=1,\cdots,N$ we have $t_i \equiv \rho_i/x_i$, $f_i \equiv x_0\partial_i G$. Note that the term $\lambda t_i$ should be regarded as an operator acting on $P_{\bm{\sigma}}(\hat{\bm{x}})$: for terms containing $x_i$, it gives a term vanishing in the limit $\rho_i \to 0$; for terms without $x_i$, it leads to a sub-sector integral through Eq.~\eqref{eq:boundary-delta}. Therefore, this operator effectively sets $\sigma_i = 0$ and $x_i = 0$ in the labeled polynomial $P_{\bm{\sigma}}(\hat{\bm{x}})$.

From Eq.~\eqref{eq:regulated-ibp}, it is clear that the IBP relations are governed by a non-commutative algebra, which accounts for many of the difficulties in integral reduction. 
On the other hand, if the derivative term $\partial_i$ is dropped, Eq.~\eqref{eq:regulated-ibp} reduces to a polynomial relation that can be described in terms of a quotient ring, which is a commutative algebra and is much simpler to handle.
The relation between IBP and quotient-ring reductions has been studied in the literature~\cite{Lee:2013hzt, Mizera:2019vvs, Weinzierl:2022eaz, Matsubara-Heo:2023hmf}. For example, it is well-known that the number of master integrals is related to the dimension of the quotient ring~\cite{Lee:2013hzt}. 
In this work, we go beyond this dimensional relation and reveal a much deeper connection between the two algebras. In particular, we will demonstrate how the missing information from the $\partial_i$ term can be recovered systematically.

Let $\mathbb K$ be the field of rational functions in the kinematic parameters and analytic regulators $\rho_i$. Denote $\bm{t}=(t_1,\cdots,t_N)$ and consider the polynomial ring $\mathbb K[\hat{\bm{x}},\bm{t}]$. Introducing $\tilde{f}_i=f_i+t_i$ and $g_i = x_i t_i - \rho_i$ for $i=1,\cdots,N$, we define the ideal
$
\mathcal{I}_\rho = \langle f_0, \tilde{f}_1, \cdots, \tilde{f}_N, g_1, \cdots, g_N \rangle
$
with the subscript $\rho$ indicating its dependence on $\rho_i$. The equivalence relations in Eq.~\eqref{eq:regulated-ibp} (without $\partial_i$) can then be formulated in the quotient ring $\mathcal{Q}_\rho = \mathbb K[\hat{\bm{x}},\bm{t}] / \mathcal{I}_\rho$. In the quotient ring, one can choose a basis~\footnote{A subtlety here is that we require the basis to be independent in the limit $\rho_i \to 0$. \cite{Matsubara-Heo:2023hmf}} such that each target polynomial can be reduced to a unique remainder as a linear combination of the basis elements. It is important to emphasize that these ``quotient-ring reduction coefficients'' are rational functions of the kinematic parameters only (after taking $\rho_i \to 0$), and is independent of $\lambda$ (since $\lambda$ is not in $\mathbb{K}$ from the beginning). The $\lambda$-dependent (but kinematics-independent) factors will reappear when we convert the quotient-ring basis elements back to Feynman integrals.

We now proceed to consider how to recover the $\partial_i$ contribution systematically. From Eq.~\eqref{eq:regulated-ibp}, one can see that in the limit $|\lambda| \to \infty$ (the large-$d$ limit), the derivative term $\partial_i$ is suppressed. Therefore, the contribution from $\partial_i$ can be organized as corrections in a $1/\lambda$ expansion. One may worry that in the large-$d$ limit, the sub-sector term in Eq.~\eqref{eq:regulated-ibp} is also suppressed. This is actually a benefit: it means that we can focus on one sector at a time, and recover the sub-sector contributions easily. Therefore, we now turn to consider the sector-wise ideal $\mathcal{I}_0 = \langle \vec{f} \, \rangle$ where $\vec{f}=(f_0,f_1,\cdots,f_N)$, and the quotient ring $\mathcal{Q} = \mathbb{K}[\hat{\bm{x}}]/\mathcal{I}_0$. Within this quotient ring, we denote the remainder of a target polynomial $\mathcal{T}(\hat{\bm{x}})$ as $\mathcal{R} \mathcal{T}$. This means that
\begin{equation}
    \mathcal{T} - \mathcal{R} \mathcal{T} = - \vec{f} \cdot \vec{Y} \xlongequal{\mathcal{Q}} 0 \,,
    \label{eq:target-quotient-reduction}
\end{equation}
where $\xlongequal{\mathcal{Q}}$ denotes equivalence in the quotient ring, and $\vec{Y}$ is a $(N+1)$-component vector consists of polynomials in $\hat{\bm{x}}$. Note that $\vec{Y}$ is not unique: it is equivalent to $\vec{Y} + \vec{Z}$ where $\vec{Z}$ is a syzygy of $\mathcal{I}_0$ satisfying $\vec{f} \cdot \vec{Z} = 0$. We will actually use this freedom to find good $\vec{Y}$'s which are closely related to good bases for IBP reduction.

Comparing Eq.~\eqref{eq:target-quotient-reduction} with Eq.~\eqref{eq:regulated-ibp}, we see that we can promote the quotient-ring equivalence to IBP equivalence by adding two correction terms:
\begin{equation}
    \mathcal{T} \xlongequal{\text{IBP}} \mathcal{R} \mathcal{T} + (0,\bm{t}) \cdot \vec{Y} + \frac{1}{\lambda} \nabla \cdot \vec{Y} \,.
    \label{eq:target-ibp-relation}
\end{equation}
where $\nabla \equiv (x_0 \partial_0, \partial_1, \cdots, \partial_N)$. The second term belongs to sub-sectors and can be treated by descending into each sub-sector. Using Eqs.~\eqref{eq:target-quotient-reduction} and \eqref{eq:target-ibp-relation} again, the third term is IBP equivalent to $\mathcal{R}(\nabla \cdot \vec{Y})/\lambda + \nabla \cdot \vec{Y}_1 / \lambda^2$ for some $\vec{Y}_1$ (suppressing sub-sector terms). Iterating this process, we see that the IBP reduction can be organized as a power expansion in $1/\lambda$ with coefficients being quotient-ring remainders.

\sectionheading{Finite structure and good bases}
The infinite-series representation introduced above is conceptually clear, but practically difficult to use. We now make the observation that, since the reduction coefficients are rational functions of $\lambda$, the sequence $\{\vec{Y}, \vec{Y}_1, \vec{Y}_2, \cdots\}$ must be finitely-generated. That is, there exist some $\ell \geq 0$ such that all the $\vec{Y}$'s can be expressed as a linear combination of $\vec{A}_0, \cdots, \vec{A}_\ell$ modulo the syzygy of $\mathcal{I}_0$. Therefore, we can focus on this invariant subspace:
\begin{equation}
    \nabla \cdot \vec{A}_j = \sum_{k=0}^{\ell} H_{jk} (-\vec{f} \cdot \vec{A}_k) + \mathcal{R}(\nabla \cdot \vec{A}_j) \,, \quad 0 \leq j \leq \ell \,,
\end{equation}
where $H_{jk}$ is in general a function of kinematic parameters. Writing $\tilde{H} = (\lambda I - H)^{-1}$ with $I$ being the identity matrix, the structure allows us to resum the infinite series into
\begin{equation}
    \mathcal{T} \xlongequal{\text{IBP}} \mathcal{R} \mathcal{T} + \sum_{k=0}^{\ell} \tilde{H}_{0k} \mathcal{R}(\nabla \cdot \vec{A}_k) + \text{sub-sectors} \,.
    \label{eq:target-ibp-reduction}
\end{equation}
Therefore, we can generate IBP reduction through a finite number of quotient-ring reductions.

At this point, it is important to note that if the matrix $H$ is indeed kinematics-dependent. There will in general exist $d$-kinematics mixed denominators in the inverse $\tilde{H}$, which will then appear in the reduction coefficients. Therefore, a good basis is one that makes $H_{jk}$ purely numeric! In fact, with a good basis, we can always utilize the freedom of choosing $\vec{A}_j$ to make $H$ upper-bidiagonal:
\begin{equation}
 H=\begin{pmatrix}
 \gamma_0&1&&0\\
 &\gamma_1&\ddots&\\
 &&\ddots&1\\
 0&&&\gamma_\ell
 \end{pmatrix},
 \label{eq:good-basis-H}
\end{equation}
where $\gamma_j$ are rational numbers related to the Newton polytope of the polynomial $G$~\cite{BerkeschForsgardPassare2014, Schultka:2018nrs}.

The structure in Eq.~\eqref{eq:good-basis-H} follows naturally from the idea of recursive reduction that brings a target to ``simpler integrals'' until reaching the basis. In our case, given an initial $\vec{A}_j$, we would like to find a new $\vec{A}_j$ which is equivalent in the syzygy sense and satisfies
\begin{equation}
    \left[ (1 - \mathcal{R}) \nabla + \gamma_j \vec{f} \, \right] \cdot \vec{A}_j = -\vec{f} \cdot \vec{A}_{j+1} \,,
    \label{eq:good-A}
\end{equation}
for some $\gamma_j$, and $\vec{f} \cdot \vec{A}_{j+1}$ is ``simpler'' than $\vec{f} \cdot \vec{A}_j$. The notion of ``simpleness'' depends on the ordering in $\mathbb{K}[\hat{\bm{x}}]$. Some apparent choices are the total degree, or the degree in one of the $x_i$'s. Besides those, Since $\mathcal{Q}$ is defined through the LP polynomial $G$, a natural ordering can be related to its Newton polytope.

The Newton polytope of $G$ is the convex hull of its monomial exponent vectors. Given a facet of the polytope, its normal vector $\bm{\omega}$ (pointing outwards) defines a natural ordering by assigning weight $\omega_i$ to $x_i$. The weight of a monomial $\bm{x}^{\bm{\alpha}}$ is $\bm{\omega} \cdot \bm{\alpha}$ and that of a polynomial is the maximal weight of its monomials. We denote the weight of $G$ along $\bm{\omega}$ as $q_{\bm{\omega}}$, and the weight of $x_0$ is then $-q_{\bm{\omega}}$.
Given an $\vec{A}_j$, we choose an $\bm{\omega}$ with $q_{\bm{\omega}} \ne 0$, and let $k_{\bm{\omega}}$ be the weight of $\vec{f} \cdot \vec{A}_j$ along $\bm{\omega}$. We would like to add syzygies to $\vec{A}_j$ such that its zeroth and $i$th components have weights at most $k_{\bm{\omega}}$ and $k_{\bm{\omega}}+\omega_i$, respectively (we assume that all the other directions already satisfy this bound, otherwise we can perform the operation for those directions first). This can be achieved by applying the lowering operation repeatedly:
\begin{equation}
    \vec{A}_j \to \vec{A}_j + \frac{1}{q_{\bm{\omega}}} \left[ \left( \vec{f} \cdot \vec{v}_{\bm{\omega}} \right) \vec{A}_j - \left( \vec{f} \cdot \vec{A}_j \right) \vec{v}_{\bm{\omega}} \right] ,
\end{equation}
where $\vec{v}_{\bm{\omega}} = (q_{\boldsymbol\omega},-\omega_1x_1,\cdots,-\omega_Nx_N)$. This leads us to Eq.~\eqref{eq:good-A} with $\gamma_j = - (k_{\bm{\omega}}+\sum_i\omega_i) / q_{\boldsymbol\omega}$.

In practice, we work from bottom up: instead of dealing with the $\vec{A}_0$ for each target, we first identify candidate values for $\gamma_j$ from the Newton polytope. We then search for candidate ``terminating'' $\vec{A}_\ell$'s satisfying $\nabla \cdot \vec{A}_\ell = -\gamma_\ell \vec{f} \cdot \vec{A}_\ell + \text{(low-weight terms without $x_0$)}$. The monomials in these low-weight terms provide candidates for good basis elements. Starting from these candidates, we try to ``lift'' $\vec{A}_{\ell}$ to $\vec{A}_{\ell-1}$ satisfying Eq.~\eqref{eq:good-A}, and so on. A legitimate set of terminating $\vec{A}_\ell$'s and a true good basis is one that can generate the entire ideal $\mathcal{I}_0$ up to a given monomial order (covering all targets) through recursive lifting. Note that the search for a good basis can be done efficiently at numeric kinematic points. In the meantime, we may utilize the freedom of choosing the basis and $\vec{A}_j$'s to make the kinematic-dependent denominators as simple as possible.
After finding all necessary $\vec{A}_j$'s, the reduction can then be performed recursively according to Eq.~\eqref{eq:target-ibp-reduction}, which naturally leads to 
\begin{equation}
    \mathcal{T} \xlongequal{\text{IBP}} \mathcal{R} \mathcal{T}
    + \sum_{k=0}^{\ell} \,
    \frac{\mathcal{R}(\nabla \cdot \vec{A}_k)}
            {\prod_{j=0}^{k}(\lambda-\gamma_j)} + \text{sub-sectors} \,.
\end{equation}

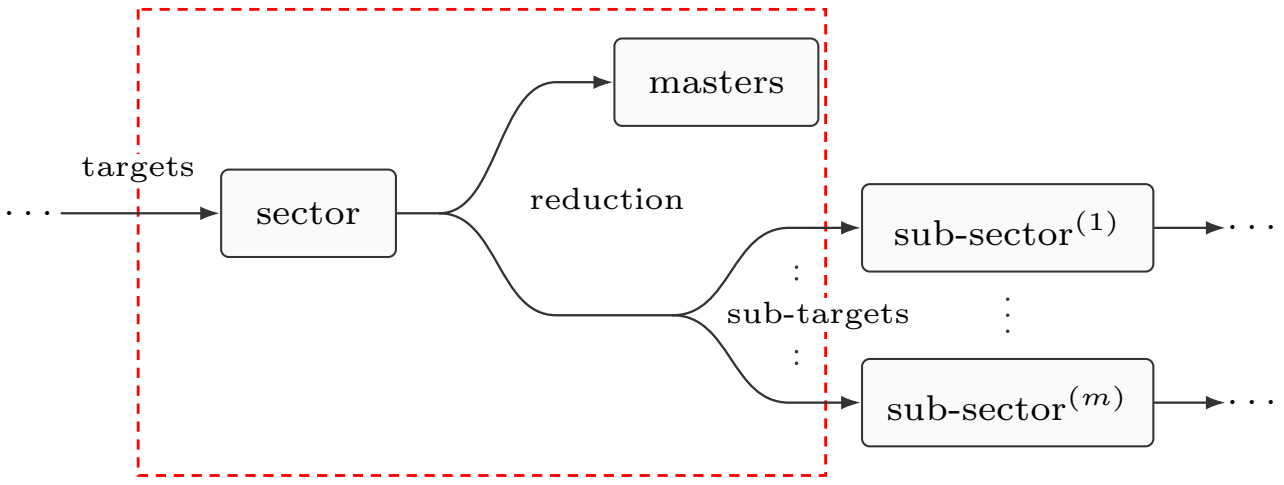
\begin{figure}[htbp]
 \centering
 \resizebox{0.98\columnwidth}{!}{% Compact vector diagram; coordinates are in millimetres.
\begin{tikzpicture}[
 x=1mm,y=1mm,
 font=\fontsize{7}{8}\selectfont,
 box/.style={draw=black!80,fill=black!2,line width=0.4pt,
   rounded corners=1.5pt,inner xsep=2.5pt,inner ysep=2.2pt,
   minimum height=6mm,outer sep=0.25pt},
 flow/.style={draw=black!80,line width=0.45pt,line cap=round},
 arrow/.style={flow,-{Latex[length=1.35mm,width=0.95mm]}},
 annotation/.style={font=\fontsize{6.5}{7.5}\selectfont,inner sep=0pt}
]
 % One node file: cut the incoming and sub-sector arrows at the sides.
 \draw[red,dash pattern=on 2pt off 1.5pt,line width=0.55pt]
   (7.3,14) rectangle (54.5,-18);
 \node[inner sep=0pt] (incoming) at (0,0) {$\cdots$};
 \node[box,minimum width=12mm] (sector) at (19,0) {sector};
 \node[box,minimum width=14mm] (masters) at (47,9) {masters};
 \node[box,minimum width=20mm] (first) at (67,-1)
   {sub-sector$^{(1)}$};
 \node[box,minimum width=20mm] (last) at (67,-13)
   {sub-sector$^{(m)}$};
 \foreach \dy in {-1.1,0,1.1}
   \fill[black!80] (67,{-7+\dy}) circle[radius=0.12mm];
 \node[inner sep=0pt] (outfirst) at (84,-1) {$\cdots$};
 \node[inner sep=0pt] (outlast) at (84,-13) {$\cdots$};

 \draw[arrow] (incoming.east) -- (sector.west);
 \node[annotation,fill=white,inner sep=0.2mm] at (7.3,3) {targets};

 % Horizontal tangents at each branch and at every box entrance.
 \draw[flow] (sector.east) -- (28,0);
 \draw[arrow] (28,0)
   .. controls (32,0) and (32,9) .. (36,9)
   -- (masters.west);
 \draw[flow] (28,0)
   .. controls (32,0) and (32,-7) .. (36,-7)
   -- (44,-7);
 \node[annotation] at (39.5,1) {reduction};

 \draw[arrow] (44,-7)
   .. controls (48,-7) and (48,-1) .. (52,-1)
   -- (first.west);
 \draw[arrow] (44,-7)
   .. controls (48,-7) and (48,-13) .. (52,-13)
   -- (last.west);
 \node[annotation,fill=white,inner sep=0.2mm] at (54,-7) {sub-targets};
 \foreach \dy in {-3.3,-2.5,2.5,3.3}
   \fill[black!80] (52.5,{-7+\dy}) circle[radius=0.12mm];

 \draw[arrow] (first.east) -- (outfirst.west);
 \draw[arrow] (last.east) -- (outlast.west);
\end{tikzpicture}%
}
 \caption{A node (dashed box) in the reduction network.}
 \label{fig:node-structure}
\end{figure}

\sectionheading{Implementation and examples}
We have implemented the above algorithm in a proof-of-concept program. Due to the recursive structure, the reduction results are naturally organized in a network of \emph{nodes} (Fig.~\ref{fig:node-structure}).
Each node records the reduction of a sector's targets to its own MIs and to sub-targets linking to the next layer of the network.
The final reduction coefficient of a target to a given MI is obtained by combining the information from all paths connecting them.

There are two-fold information-sharing in this network structure. First, different targets can share the same intermediate sub-targets, and the reduction coefficients of the latter can be reused. Second, the reduction coefficients within each node are recursively constructed from lifting the same $\vec{A}_j$'s. Therefore, the evaluation of the reduction coefficients automatically benefits from reusing these common sub-expressions without any additional effort. Furthermore, such a structure also provides a natural way to obtain explicit expressions of the reduction coefficients in a nice form (although it may not be necessary for numerical evaluation). The $d$-dependent factors are already explicitly factorized. The kinematics-dependent functions are constructed sector-by-sector, where the denominator structure is relatively simple. As a result, the final expression automatically resembles a partial-fraction form. 

\begin{figure}[htbp]
 \centering
 \begin{minipage}[b]{0.44\columnwidth}
  \centering
  \scalebox{0.55}{\begin{tikzpicture}[
  x=1mm,y=1mm, font=\large,
  line width=0.6pt, line cap=round,
  incoming/.style={-{Latex[length=1.4mm,width=1mm]}},
  index/.style={font=\footnotesize,inner sep=1.5pt}
]
  \coordinate (a) at (0,9);
  \coordinate (b) at (-4,0);
  \coordinate (c) at (0,-9);
  \coordinate (d) at (17,9);
  \coordinate (e) at (34,9);
  \coordinate (f) at (34,-9);
  \coordinate (g) at (17,-9);
  \draw (c)--node[index,below]{$D_1$}(g)
           --node[index,below]{$D_6$}(f)
           --node[index,right]{$D_7$}(e)
           --node[index,above]{$D_8$}(d)
           --node[index,above]{$D_4$}(a)
           --node[index,above left]{$D_3$}(b)
           --node[index,below left]{$D_2$}(c);
  \draw (d)--node[index,right]{$D_5$}(g);
  \draw[incoming] (-7,16) node[above left]{$p_1$} -- (a);
  \draw[incoming] (-15,0) node[left]{$p_2$} -- (b);
  \draw[incoming] (-7,-16) node[below left]{$p_3$} -- (c);
  \draw[incoming] (41,-16) node[below right]{$p_4$} -- (f);
  \draw[incoming] (41,16) node[above right]{$p_5$} -- (e);
\end{tikzpicture}}
 \end{minipage}\hfill
 \begin{minipage}[b]{0.52\columnwidth}
  \centering
  \scalebox{0.55}{\begin{tikzpicture}[
  x=1mm,y=1mm, font=\large,
  line width=0.6pt, line cap=round,
  incoming/.style={-{Latex[length=1.4mm,width=1mm]}},
  index/.style={font=\footnotesize,inner sep=1.5pt}
]
  \coordinate (v1) at (16,9);
  \coordinate (v2) at (35,0);
  \coordinate (v3) at (54,-9);
  \coordinate (v4) at (0,-9);
  \coordinate (v5) at (0,9);
  \coordinate (v6) at (35,9);
  \coordinate (v7) at (54,9);
  \coordinate (v8) at (35,-9);
  \coordinate (v9) at (16,-9);
  \draw (v5)--node[index,above]{$D_1$}(v1)
            --node[index,above]{$D_2$}(v6)
            --node[index,above]{$D_5$}(v7)
            --node[index,right]{$D_{10}$}(v3)
            --node[index,below]{$D_9$}(v8)
            --node[index,below]{$D_7$}(v9)
            --node[index,below]{$D_6$}(v4)
            --node[index,left]{$D_{11}$}(v5);
  \draw (v1)--node[index,left]{$D_3$}(v9);
  \draw (v6)--node[index,left]{$D_4$}(v2)
            --node[index,left]{$D_8$}(v8);
  \draw[incoming] (-7,-16) node[below left]{$p_1$} -- (v4);
  \draw[incoming] (-7,16) node[above left]{$p_2$} -- (v5);
  \draw[incoming] (47,0) node[right]{$p_3$} -- (v2);
  \draw[incoming] (61,16) node[above right]{$p_4$} -- (v7);
  \draw[incoming] (61,-16) node[below right]{$p_5$} -- (v3);
  \fill (v2) circle[radius=0.3mm];
\end{tikzpicture}}
 \end{minipage}
 \caption{Massless five-point diagrams.}
 \label{fig:massless-five-point}
\end{figure}
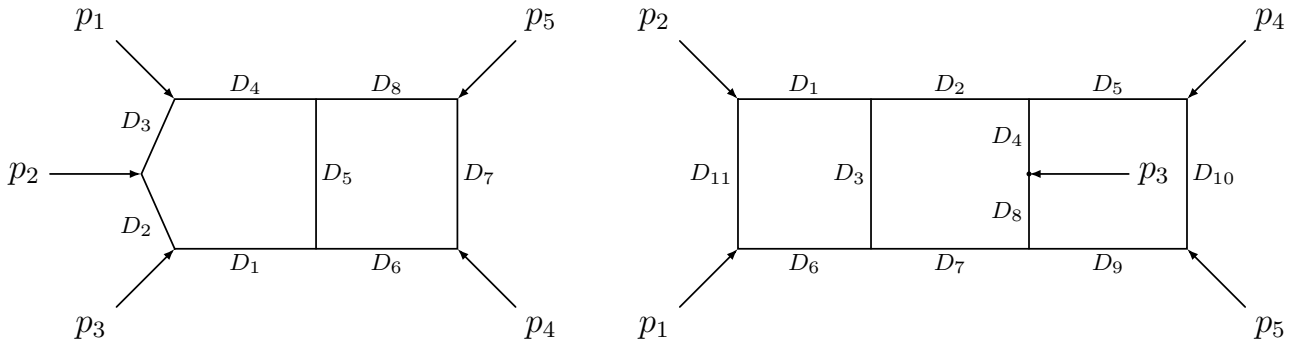

We have provided a proof-of-concept program for processing the output of our reduction. It can evaluate the reduction coefficients numerically, or convert them into explicit expressions. The program, together with the node-package for some examples, are available at Zenodo~\cite{wang_2026_24533646}.
In the following, we present some non-trivial examples shown in Fig.~\ref{fig:massless-five-point} to demonstrate the efficiency of our method.

\emph{Massless pentabox.} --- We first consider the on-shell massless planar two-loop pentabox.
We reduce 3,545 targets with 1--8 dots to a good basis of 61 MIs.
We run Kira~3.1~\cite{Lange:2025fba} and our program on the same AMD EPYC 9754 server with a budget of 24 CPU cores each.
We let Kira take advantage of our good basis, which simplifies its reduction coefficients without employing the search algorithm of Ref.~\cite{Usovitsch:2020jrk}. Still, our program is able to reduce all targets at virtually no computational cost (over 4 orders of magnitude faster) compared with Kira.

Our program also produces a much smaller node-package than Kira's output.
The node-package serves two purposes: it can be used to evaluate the reduction coefficients numerically, or to convert them into explicit expressions. For the former, we observe that the evaluation of our node-package is about 300 times faster than evaluating the rational functions in Kira's output. For the latter, we note that the original Kira output is very huge, since each reduction coefficients is written with a common denominator. For a fair comparison, we first apply partial-fraction decomposition using \texttt{pfd.lib}~\cite{Boehm:2020ijp} to Kira's output. This adds some additional time to the already very expensive reduction of Kira. We then convert the node-package into explicit expressions, which takes much less time than the partial-fraction alone. The resulting expressions naturally keep the recursive structure of our reduction, and are even smaller than the partial-fractioned Kira output.

\par\smallskip
\begingroup
 \begin{ruledtabular}
 \small
 \setlength{\tabcolsep}{2.5pt}
 \begin{tabular}{lcc@{\hspace{3pt}}c@{\hspace{3pt}}ccc}
  & \multicolumn{2}{c}{Reduction}
  & & \multicolumn{1}{c}{Evaluation}
  & \multicolumn{2}{c}{Conversion}\\
  \cline{2-3}\cline{5-5}\cline{6-7}
  \noalign{\vskip 3pt}
  Method & Time & Size & \smash{\rule{0.4pt}{5.7ex}} & Time & Time & Size\\[1pt]
  \hline
  Kira      & 1,314 & 2.406 & & 30  & 112 & 0.8 \\
  This work & 0.027 & 0.002 & \smash{\rule{0.4pt}{4.9ex}} & 0.1 & 1.0 & 0.4 \\
 \end{tabular}
 \end{ruledtabular}
\endgroup
\par\smallskip

We summarize the above comparisons in the table above. The times for reduction and for converting expressions are measured in core-hours, and the file sizes are in GB. The times for single-threaded evaluation are measured in seconds.

\emph{Nonplanar three-loop family.} --- Our second example is the massless three-loop five-point topology in Fig.~\ref{fig:massless-five-point}.
To our knowledge, the IBP reduction for this family has not previously been published.
We consider 948 targets with 2 dots across the top sector and its subsectors.

We attempt to reduce these targets with Kira, which spends about 2.4 core-hours to generate the IBP equations. The number of equations required for the reduction is about 11 million (634~MB), and solving them at one finite-field probe takes 466~s. At this cost, reconstructing the full reduction with Kira would be impractical.

On the other hand, our program reduces these targets to a good basis in 2.8 core-hours and produces a 48~MB node-package. A single finite-field evaluation takes just 0.03~s, and we obtain a 32~MB analytic reduction in 0.4 core-hours. We note that for such complicated problems, it is probably more practical to reduce the amplitude as a single target, instead of individual integrals.

\sectionheading{Conclusion}
Feynman integral reduction is a critical step in computing scattering amplitudes and correlation functions, and predicting cross sections in phenomenologically relevant processes. It has become the main bottleneck in many state-of-the-art calculations, and has motivated many recent developments in the field.

In this Letter, we have uncovered a beautiful structure behind the reduction process. It allows us to open the black box of IBP reduction and understand how the coefficients are assembled in a recursive manner. We can then compute these ingredients separately at high efficiency, bypassing the finite-field reconstruction of the full reduction coefficients. The mathematical structure also gives a constructive principle for finding good bases with $d$-kinematics factorized denominators. In the meantime, we can use the freedom of choosing basis in each sector to simplify the kinematics-dependent denominators. This could be useful for finding bases that are more suitable for differential equations, where the denominators are dictated by Landau singularities.

Our method reduces state-of-the-art Feynman integrals rapidly and produces node-packages that are small in size and fast to evaluate.
It makes previously unreported reductions feasible within a practical computing budget. 
These gains put more demanding calculations within reach, and open the road towards more precise theoretical predictions for important processes at the LHC and future colliders, enabling more stringent tests of the Standard Model and searches for new physics. Our approach can also be applied to other problems in high-energy physics, gravitational physics and cosmology.

\vspace{2ex}

\sectionheading{Acknowledgments} This work was supported in part by the National Natural Science Foundation of China under Grant No. 12535003, 12375097 and 12547104. Large Language Models (LLMs) were used to help developing the programs used by this work. The manuscript was written by the authors, who take full responsibility for the scientific content of the work.

\bibliographystyle{apsrev4-1}
\bibliography{inspire,global}

\clearpage
\appendix*
\setcounter{secnumdepth}{2}
\section{}

\subsection{The Newton lowering transform}

Our construction of a good basis and the associated vectors $\vec{A}_j$ relies on the Newton-lowering transform
\begin{equation}
  \vec{A}_j \to \vec{A}_j + \frac{1}{q_{\bm{\omega}}} \left[ \left( \vec{f} \cdot \vec{v}_{\bm{\omega}} \right) \vec{A}_j - \left( \vec{f} \cdot \vec{A}_j \right) \vec{v}_{\bm{\omega}} \right] ,
\end{equation}
where $\vec{v}_{\bm{\omega}} = (q_{\boldsymbol\omega},-\omega_1x_1,\cdots,-\omega_Nx_N)$. It is easy to see that the transform preserves $\vec{f} \cdot \vec{A}_j$.
To see how it may reduce the weight of $\nabla \cdot \vec{A}_j$ along $\bm{\omega}$, and how the associated $\gamma_j$ arises, we rewrite it as
\begin{equation}
 \vec A_j \to \frac{1}{q_{\bm{\omega}}}
 \left[L_{\bm{\omega}}\vec A_j - \left(\vec f\cdot\vec A_j\right)\vec v_{\bm{\omega}}\right],
 \label{eq:newton-source-factor}
\end{equation}
where
\begin{equation}
L_{\bm{\omega}} \equiv q_{\bm{\omega}}+\vec f\cdot\vec v_{\bm{\omega}}
=x_0(q_{\bm{\omega}}G-\sum_i\omega_i x_i\partial_iG) \,.
\label{eq:L-omega-def}
\end{equation}

Consider any normal vector $\bm{\nu}$ with $q_{\bm{\nu}} \neq 0$, that may or may not be $\bm{\omega}$. 
By definition, the weight of each monomial in $G$ along $\bm{\nu}$ is at most $q_{\bm{\nu}}$, while the weight of $x_0$ is $-q_{\bm{\nu}}$. Therefore, the weight of $L_{\bm{\omega}}$ along $\bm{\nu}$ is non-positive. On the other hand, the weights of the components of $\vec{v}_{\bm{\omega}}$ along $\bm{\nu}$ are $(0, \nu_1, \ldots, \nu_N)$. Let $k_{\bm{\nu}}$ be the weight of $\vec{f} \cdot \vec{A}_j$ along $\bm{\nu}$. The above considerations show that, if the weights of the components of $\vec{A}_j$ along $\bm{\nu}$ already satisfy the upper bounds $(k_{\bm{\nu}},k_{\bm{\nu}}+\nu_1,\ldots,k_{\bm{\nu}}+\nu_N)$, the transform in Eq.~\eqref{eq:newton-source-factor} preserves these bounds.

We now consider the direction $\bm{\omega}$ itself. Suppose the monomials in $G$ with the maximal weight along $\bm{\omega}$ is $\bm{x}^{\bm{\alpha}}$ (there can be several different $\bm{\alpha}$'s). Plugging this into the definition of $L_{\bm{\omega}}$ gives a term $x_0\left(q_{\bm{\omega}}-\bm{\omega}\cdot\bm{\alpha}\right)\bm{x}^{\bm{\alpha}}$. Since $q_{\bm{\omega}} = \bm{\omega} \cdot \bm{\alpha}$ by definition, this term vanishes. This shows that the weight of $L_{\bm{\omega}}$ along $\bm{\omega}$ is strictly negative. Therefore, by repeatedly applying the transform, the weights of $\vec{A}_j$ components along $\bm{\omega}$ can be reduced until they satisfy the desired upper bounds. After that, we can apply it again for the convenience of the arguments below.

We now consider the behavior of $\nabla \cdot \vec{A}_j$ after the final application of $L_{\bm{\omega}}$, and show how it takes the form
\begin{equation}
    \nabla \cdot \vec{A}_j = - \gamma_j \vec{f} \cdot \vec{A}_j - \vec{f} \cdot \vec{A}_{j+1} + \mathcal{R} ( \nabla \cdot \vec{A}_j ) \,,
    \label{eq:nabla-A}
\end{equation}
with $\vec{f} \cdot \vec{A}_{j+1}$ and $\mathcal{R} ( \nabla \cdot \vec{A}_j )$ having weights below $k_{\bm{\omega}}$ along $\bm{\omega}$, and $\gamma_j = - (k_{\bm{\omega}}+\sum_i\omega_i) / q_{\boldsymbol\omega}$. Since the weight of $L_{\bm{\omega}}$ is strictly negative, acting $\nabla$ on the first term in Eq.~\eqref{eq:newton-source-factor} leads to terms with lower weights that belong to either $\vec{f} \cdot \vec{A}_{j+1}$ or the remainder. So we only need to deal with the second term.

Consider a monomial $x_0^\beta\bm{x}^{\bm{\alpha}}$ in $-\vec f \cdot \vec A_j$. Its weight is given by $k=\bm{\omega}\cdot\bm{\alpha}-q_{\bm{\omega}}\beta$. The result of acting $\nabla$ on the term $x_0^\beta\bm{x}^{\bm{\alpha}} \vec{v}_{\bm{\omega}}/q_{\bm{\omega}}$ is $\gamma(\bm{\omega},k) x_0^\beta\bm{x}^{\bm{\alpha}}$, with
\begin{equation}
  \gamma(\bm{\omega},k) = \beta - \sum_i \frac{\omega_i (\alpha_i + 1)}{q_{\bm{\omega}}} = -\frac{k + \sum_i \omega_i}{q_{\bm{\omega}}} \,.
  \label{eq:newton-descent-coefficient}
\end{equation}
Since the weight of $\vec f \cdot \vec A_j$ is $k_{\bm{\omega}}$, the leading-weight terms in $\nabla \cdot \vec{A}_j$ is then given by $-\gamma_j \vec{f} \cdot \vec{A}_j$, with $\gamma_j = \gamma(\bm{\omega},k_{\bm{\omega}})$.

Consider a baby example with $G=x_1+x_1^2+x_2^2$. The normals with nonzero
$q$ are $\bm{\nu}=(1,1)$ and $\bm{\omega}=(-2,-1)$, with
$q_{\bm{\nu}}=2$ and $q_{\bm{\omega}}=-2$. The ideal generators are
\begin{equation}
  f_0 = x_0 G - 1 \,, \quad f_1 = x_0 (1 + 2x_1) \,, \quad f_2 = 2x_0 x_2 \,.
\end{equation}
Equation~\eqref{eq:L-omega-def} gives $L_{\bm{\nu}}=x_0x_1$ and
$L_{\bm{\omega}}=2x_0x_1^2$. Take
\begin{equation}
 \vec A=
 \begin{pmatrix}
  -x_2P\\
  x_2Q\\
  \dfrac12[GP-(1+2x_1)Q+R]
 \end{pmatrix},
\end{equation}
where
\begin{align}
 P&=1+\frac32 x_0(x_0+x_1^3), \nonumber\\
 Q&=x_1\left[\frac13+\frac32x_1+x_0(1+x_0)\right],
 \\
 R&=\frac12\left[3x_1^2(1-x_1)+x_0\bigl(x_1-3+x_1^3(3x_1+2x_0)\bigr)\right] \,.
 \nonumber
\end{align}
We have
\begin{equation}
 \vec f\cdot\vec A=x_2(P+x_0R) \,,
\end{equation}
with weights $k_{\bm{\nu}}=k_{\bm{\omega}}=1$.
The component weights of $\vec A$ are $(2,3,3)$ along $\bm{\nu}$ and
$(3,1,2)$ along $\bm{\omega}$, exceeding the corresponding bounds
$(1,2,2)$ and $(1,-1,0)$. The weight of $\nabla \cdot \vec{A}$ is $3$, which apparently does not satisfy the desired relation \eqref{eq:nabla-A}.

There is freedom to choose the final direction of the lowering transform. For that we choose $\bm{\omega}$, and we first apply Eq.~\eqref{eq:newton-source-factor} along $\bm{\nu}$, giving $\vec{A} \to \vec{A}'$. The component weights of $\vec{A}'$ are now $(1,2,2)$ along $\bm{\nu}$, satisfying the bounds, while those along $\bm{\omega}$ remain $(3,1,2)$. We then apply Eq.~\eqref{eq:newton-source-factor} along $\bm{\omega}$ two times, and obtain $\vec{A}' \to \vec{A}''$. The component weights of $\vec{A}''$ along $\bm{\omega}$ are now $(1,-1,0)$, satisfying the bounds, while preserving the bounds along $\bm{\nu}$. The weight of $\nabla \cdot \vec{A}''$ along $\bm{\omega}$ is now $1$, and $\gamma(\bm{\omega},k_{\bm{\omega}})=-1$ Eq.~\eqref{eq:newton-descent-coefficient}. It is easy to check that $\nabla\cdot\vec{A}'' - \vec{f} \cdot \vec{A}'' = x_2$ has weight $-1$ along $\bm{\omega}$, below the weight $k_{\bm{\omega}}=1$ of $\vec{f} \cdot \vec{A}''$.

\subsection{Bottom-up construction}

We now describe the bottom-up construction of the vectors $\vec{A}_j$, and the determination of the good basis in the meantime. 

We first choose a standard monomial basis $B$ for the quotient ring $\mathcal{Q}$. This can be done in any convenient monomial order, except that we require $B$ does not contain $x_0$. We also consider all facets of the Newton polytope of $G$ and their associated normals. This gives us a set of candidate $\gamma$'s according to Eq.~\eqref{eq:newton-descent-coefficient}.

We start from scratch and build up the set of $\vec{A}$'s recursively. Let $E$ be a basis of the linear space generated by the polynomials $(-\vec f\cdot\vec A)$ for all $\vec{A}$'s already obtained. For a candidate $\gamma$, we seek a new vector $\vec A$ for which $\nabla\cdot\vec A+\gamma\,\vec f\cdot\vec A$ lies in $\operatorname{span}(B \cup E)$. This can be done by solving a linear system of equations for the unknown coefficients of the monomials in $\vec{A}$. We denote the collection of these unknown coefficients by $\vec{c}$. The operations $\vec{f} \cdot \vec{A}$ and $\nabla \cdot \vec{A}$ can then be expressed as linear operations on $\vec{c}$, denoted by matrices $M_0$ and $M_1$, respectively. We further denote the coefficient matrices of $B$ and $E$ by $M_B$ and $M_E$, respectively. The lifting condition then becomes
\begin{equation}
(M_1+\gamma M_0) \vec{c} = M_B \vec{b} + M_E \vec{e} \,.
\label{eq:recursive-relation-lifting}
\end{equation}
We further require that $\gamma$ coincides with $\gamma(\bm{\omega},k_{\bm{\omega}})$ for some $\bm{\omega}$, with $k_{\bm{\omega}}$ being the weight of $\vec{f} \cdot \vec{A}$ along $\bm{\omega}$. This imposes constraints on the components of $\vec{A}$: the leading-weight terms of the $i$th component of $\vec{A}$ should coincide with the leading terms in
\begin{equation}
\frac{\omega_i}{q_{\bm{\omega}}}x_i
(\vec f\cdot\vec A) \,, \quad (i=1,\ldots,N) \,,
\label{eq:euler-condition}
\end{equation}
This can be implemented as linear constraints on $\vec{c}$, which should be solved together with Eq.~\eqref{eq:recursive-relation-lifting}.

After such recursive lifting until closure, we check whether $E$ spans the ideal $\mathcal I_0$ within a given degree bound. If not, we change the monomial basis $B$ until the spanning condition is satisfied. This give us a good basis. Note that the above operation can be done with $d$ and kinematic parameters fixed as finite field numbers, and the search is actually very fast.

The set of $\vec{A}$'s required for the spanning condition usually involves only relatively low-degree polynomials. To reduce a given target polynomial with high degree, we will need high-degree $\vec{A}$'s as well. In practice, we don't have to solve the linear system again, since they can be generated by multiplying monomials to the existing $\vec{A}$'s. For such purpose, the condition around Eq.~\eqref{eq:euler-condition} is very useful.
Consider a monomial $\bm{x}^{\bm{\beta}}$ and a vector $\vec{A}$ satisfying the condition, the product rule gives
\begin{equation}
 \begin{aligned}
 \nabla\cdot(\bm{x}^{\bm{\beta}}\vec A)
 &=-\gamma(\bm{\omega},k_{\bm{\omega}}+\bm{\omega} \cdot \bm{\beta})\,\vec f\cdot(\bm{x}^{\bm{\beta}}\vec A)\\
 &+ \text{lower-weight terms} \,.
 \end{aligned}
\end{equation}
Therefore, the product $\bm{x}^{\bm{\beta}}\vec{A}$ can be directly used to reduce higher-degree targets, with the corresponding $\gamma$ available for free.

\subsection{Infinite-dimensional quotient rings}

In the main text, we have assumed that the quotient ring $\mathcal{Q}$ is finite-dimensional, which is the case for isolated critical points of $G$~\cite{Lee:2013hzt}. In this appendix, we discuss the case of non-isolated critical points, which can lead to infinite-dimensional $\mathcal{Q}$ and magic relations~\cite{Crisanti:2026rbc, Wu:2026xea}.

In our formulation, the relation between non-isolated critical points and magic relations can be clearly seen from the syzygy structure of the quotient ring. For a syzygy $\vec{Z}$ satisfying $\vec{f} \cdot \vec{Z} = 0$, the IBP relation is given by
\begin{equation}
 0 \xlongequal{\text{IBP}} (0,\bm t)\cdot\vec Z
 +\frac{1}{\lambda}\nabla\cdot\vec Z \,.
 \label{eq:nonisolated-boundary-certificate}
\end{equation}
The first term belongs to sub-sectors. Following the recursive reduction described in the main text, the second term can be further reduced to
\begin{equation}
 \frac{\mathcal R(\nabla\cdot\vec Z)}{\lambda}
 +\frac{\nabla\cdot\vec Y_1}{\lambda^2}
 \,,
 \label{eq:syzygy-top-sector-remainders}
\end{equation}
and so on.

In our case, the number of variables and that of the ideal generators are equal. As a result, for a finite-dimensional $\mathcal{Q}$, the syzygy module is generated by Koszul syzygies. A Koszul syzygy takes the form
\begin{equation}
  \vec{Z}_K = f_j \vec{e}_i - f_i \vec{e}_j \,,
\end{equation}
where $\vec{e}_i$ is the unit vector in the $i$-th direction. In this case, the first term in Eq.~\eqref{eq:syzygy-top-sector-remainders} vanishes, and the second term can be chosen to vanish as well. The resulting IBP relation is then a trivial relation within some of the sub-sub-sectors.

On the other hand, when $\mathcal Q$ is infinite-dimensional, $\vec Z$ can be non-Koszul, and the first term in Eq.~\eqref{eq:syzygy-top-sector-remainders} can be nonzero. In this case, Eq.~\eqref{eq:syzygy-top-sector-remainders} can generate nontrivial IBP relations among top-sector integrals (and sub-sector ones). Therefore, while there are infinitely many top-sector quotient ring basis elements, they are actually related in the IBP sense. As a result, only finitely many master integrals remain in the top sector, and the IBP reduction can be completed.

Besides IBP relations among top-sector integrals, the non-Koszul syzygies can also generate magic relations among integrals belonging to different sub-sectors. This happens when the two terms in Eq.~\eqref{eq:syzygy-top-sector-remainders} can be made to vanish simultaneously, leaving only sub-sector terms in Eq.~\eqref{eq:nonisolated-boundary-certificate}. 

As an example, consider the equal-mass one-loop bubble family at $p^2 = 0$. The LP polynomial is
\begin{equation}
G=x_1+x_2+m^2(x_1+x_2)^2 \,,
\end{equation}
with the ideal generators
\begin{equation}
  f_0 = x_0 G - 1 \,, \quad f_1 = f_2 = x_0(1 + 2 m^2 (x_1 + x_2)) \,.
\end{equation}
The top-sector quotient ring $\mathcal Q$ has an infinite basis that can be chosen as
\begin{equation}
  1,x_1,x_1^2,\ldots \,,
\end{equation}
It is easy to see that $\vec Z=(0,x_1^n,-x_1^n)$ for nonnegative integers $n$ are non-Koszul syzygies, since $x_1^n$ has a nonzero remainder in $\mathcal Q$. For $n > 0$, Eq.~\eqref{eq:nonisolated-boundary-certificate} generates relations
\begin{equation}
  x_1^{n-1} \xlongequal{\text{IBP}} \frac{\lambda}{n} x_1^n t_2 \,,
\end{equation}
that can be used to reduce all top-sector integrals to sub-sector ones. For $n = 0$, Eq.~\eqref{eq:nonisolated-boundary-certificate} gives a magic relation
\begin{equation}
t_1 \xlongequal{\text{IBP}} t_2 \,,
\end{equation}
between the two sub-sectors.

The above discussions show that our sector-by-sector method can still be applied to the case of non-isolated critical points, without explicitly introducing analytic regulators to make the quotient ring finite-dimensional.

\end{document}